\documentclass[aps,prmaterials,reprint,superscriptaddress,longbibliography,floatfix]{revtex4-2}
\usepackage[T1]{fontenc}
\usepackage{graphicx}
\usepackage{amsmath,amssymb}
\usepackage{bm}
\usepackage[colorlinks=true,allcolors=blue]{hyperref}
\graphicspath{{figs/}}
\newcommand{\Vz}{V$^{0*}$}
\newcommand{\Vm}{V$^{-}$}
\newcommand{\NV}{NV$^{-}$}
\newcommand{\us}{\mu\mathrm{s}}
\newcommand{\ppm}{\mathrm{ppm}}
\newcommand{\TE}{{}^5E}
\newcommand{\TT}{{}^5T_2}

\begin{document}

\title{Strong spin decoherence caused by high spin and tetrahedral symmetry\\ of the excited neutral vacancy in diamond}

\author{Chikara Shinei}
\email{shinei.chikara.fb@u.tsukuba.ac.jp}
\affiliation{Department of Applied Physics, Institute of Pure and Applied Sciences, University of Tsukuba, Tsukuba, Ibaraki 305-8573, Japan}
\affiliation{Japanese-French Laboratory for Semiconductor Physics and Technology J-FAST, CNRS, University Grenoble Alpes, Grenoble INP, University of Tsukuba, Tsukuba, Japan}

\date{December 22, 2026}

\begin{abstract}
The excited neutral vacancy in diamond, \Vz{} (${}^5A_2$, $S=2$), can be spin polarized optically at room temperature. Recent pulsed electron paramagnetic resonance fixed its cubic splitting at $16.2$~kHz and gave a Hahn-echo time $T_2=65~\us$ and a dephasing time $T_2^*=8.4~\us$ in $^{12}$C-enriched diamond, but not which spins set these times. We calculate the decoherence of \Vz{} under those conditions, for baths of nitrogen (P1), \NV{}, \Vm{} and \Vz{}, with a cluster-correlation expansion in which bath spins exchange in correlated pairs. We add the inversion of bath spins by the refocusing pulse. Because the pulse length was not reported, we take a typical value of 32~ns as reference and simulate the range from 16 to 137~ns. Per spin, \Vz{} is the strongest source of echo decay: 33~ppb of \Vz{} limits $T_2$ to $65~\us$ at any pulse length, against 45--59~ppb of \Vm{} and 0.22--0.52~ppm of P1. The cause is not the internal noise of the \Vz{} bath, which the cubic splitting largely suppresses. It is that a spin of 2 carries a large moment, and that tetrahedral symmetry leaves no quadratic zero-field splitting, so that the pulse inverts every \Vz{} together with the observed one. These concentrations are upper bounds for the measured crystal. The reported average of 1.4~ppm of P1 exceeds them and also gives too short a $T_2^*$, so the probed volume must contain less paramagnetic nitrogen. We propose two measurements that separate the candidates: $T_2$ against $\pi$-pulse length, which responds strongly for P1 and \Vm{} but weakly for \Vz{}, and $T_2$ against optical excitation, which responds strongly only for \Vz{}.
\end{abstract}

\maketitle

\section{Introduction}

Spin defects in diamond lose coherence to the paramagnetic spins around them. The best-understood case is the negatively charged nitrogen-vacancy (\NV{}) center in a bath of substitutional nitrogen (P1), where both the Hahn-echo time $T_2$ and the dephasing time $T_2^*$ scale inversely with the P1 concentration \cite{bauch,shinei22,park22,park26}. Irradiation adds vacancies to this bath. In a previous calculation we found that vacancies which aggregate into multivacancy complexes are weaker baths than the same number of isolated spins, because the complexes have low symmetry and several inequivalent orientations \cite{shinei26}. The converse is that an isolated vacancy, with high spin and high symmetry, should be a strong source of decoherence.

The neutral vacancy V$^0$ is diamagnetic in its ground state \cite{coulson} but has a long-lived ${}^5A_2$ excited state with $S=2$ and $T_d$ symmetry, which we denote \Vz{}. It was identified by van Wyk \textit{et al.}\ \cite{vanwyk}. Two recent studies have made it a practical spin system. Mindarava \textit{et al.}\ \cite{mindarava} polarized it at room temperature with 405-nm light, used it to hyperpolarize $^{13}$C nuclei, and measured its coherence. Smith \textit{et al.}\ \cite{sjsmith} showed that the optical polarization is a rank-4 (hexadecapolar) alignment. Both found a cubic zero-field splitting of 16~kHz.

Table~\ref{tab:exp} lists the coherence data for the $^{12}$C-enriched crystal of Ref.~\cite{mindarava}. The concentrations of \Vz{} and \Vm{} and the lengths of the echo pulses were not reported, so the origin of $T_2$ and $T_2^*$ is open. For the pulse length, on which the inversion of bath spins depends, we therefore use a typical value as reference and simulate a range around it. Here we calculate how strongly each candidate spin decoheres \Vz{} under these conditions. We then turn the result around: we give the concentrations that are compatible with the measurement, and the experiments that would identify the dominant spin.

\section{Model}

\subsection{Spins}

In $T_d$ symmetry the quadratic term $\mathbf S\cdot\mathbf D\cdot\mathbf S$ vanishes, and the first allowed zero-field term is cubic \cite{low,imura},
\begin{equation}
\mathcal H_a=\frac a6\left[S_x^4+S_y^4+S_z^4-\frac{S(S+1)(3S^2+3S-1)}5\right].
\label{eq:Ha}
\end{equation}
For $\mathbf B\parallel[100]$ and a Zeeman energy far above $a$, it shifts the level $M$ by $aO_M$ with $O_M=(0.1,-0.4,0.6,-0.4,0.1)$ for $M=-2,\dots,2$. We use $a=16.2$~kHz as an ordinary frequency and $g=2.0033$ \cite{vanwyk}.

\begin{table}[t]
\caption{\label{tab:exp}Conditions and results of Ref.~\cite{mindarava} for the $^{12}$C-enriched crystal, used as input here.}
\begin{ruledtabular}
\begin{tabular}{ll}
Field & 342.0 mT $\parallel$ [100] (9.59 GHz)\\
Temperature & room temperature\\
$^{13}$C & 50 ppm\\
Average [P1] & 1.4 ppm, spatially inhomogeneous\\
Irradiation & 10 MeV e$^-$, $1\times10^{17}$ cm$^{-2}$, 800 $^\circ$C\\
$|a|$ & 16.2(3) kHz\\
Sequence & $\beta$--$\tau$--$\pi$--$\tau$--echo, $\beta=\pi/6$\\
$T_2$, $T_2^*$ & 65 $\us$, 8.4 $\us$\\
$T_{1,\mathrm{eff}}$ & 1.03 ms\\
{[\Vz{}]}, [\Vm{}], $t_\pi$ & not reported\\
\end{tabular}
\end{ruledtabular}
\end{table}

\begin{figure*}
\includegraphics[width=0.95\textwidth]{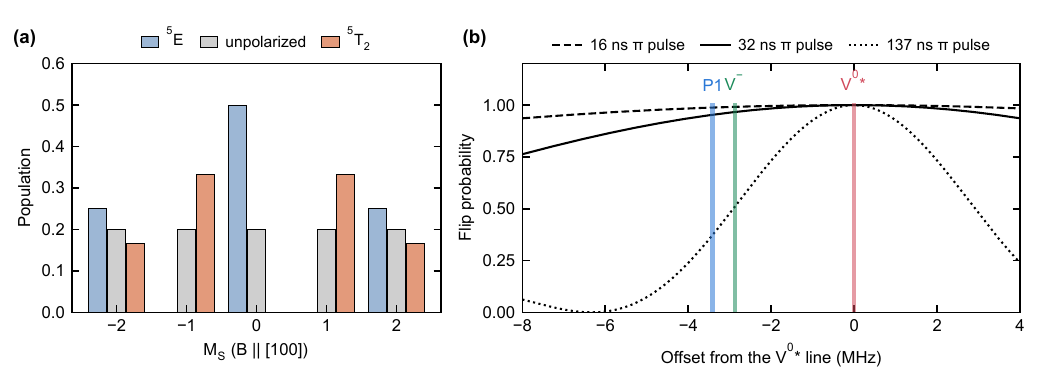}
\caption{\label{fig:1}(a) Populations of the \Vz{} sublevels at high field along [100], for complete optical polarization into the $\TE$ or $\TT$ zero-field manifold and without polarization. (b) Probability that a spin-1/2 is inverted by a rectangular $\pi$ pulse resonant with \Vz{}, against its offset, for three pulse lengths. Vertical bars mark \Vz{}, \Vm{} and the central ($m_I=0$) line of P1. The other two P1 lines lie at $-97$ and $+90$~MHz. The 137-ns length is that of the spin-lock field in Ref.~\cite{mindarava}; see Sec.~\ref{sec:conc}.}
\end{figure*}

Optical pumping can only unbalance the two zero-field manifolds, $\TE$ and $\TT$ \cite{mindarava,sjsmith}. In high field along [100] the populations are then
\begin{equation}
p_M=\tfrac15+w\,O_M,\qquad -\tfrac13\le w\le\tfrac12 .
\label{eq:pop}
\end{equation}
The limits are complete polarization into $\TT$ ($w=-1/3$, $M=0$ empty) and into $\TE$ ($w=1/2$, half of the spins in $M=0$); see Fig.~\ref{fig:1}(a). Reference~\cite{sjsmith} finds an excess in $\TT$. We therefore use $w=-1/3$ and quote $w=1/2$ for comparison. In neither limit are all spins in $M=0$.

The other bath spins are:
(i) P1, $S=1/2$, $g=2.0024$, with the $^{14}$N hyperfine splitting of 93.5~MHz, common to the four Jahn-Teller axes for this field \cite{ssmith,cook};
(ii) \Vm{}, $S=3/2$, $g=2.0027$, without zero-field splitting \cite{isoya};
(iii) \NV{}, $S=1$, $D=2.87$~GHz, $g=2.0028$. Its four axes all make $54.7^\circ$ with the field, and its transitions at 9.70, 9.76 and 19.46~GHz are more than 100~MHz from the \Vz{} line.
These baths are unpolarized. The central P1 line, with second-order hyperfine shifts included, and the \Vm{} line lie 3.4 and 2.9~MHz below \Vz{}. Spins occupy random positions, and their couplings are point-dipolar. We give concentrations in ppm ($1~\ppm=1.76\times10^{17}$~cm$^{-3}$).

\subsection{Decay channels}

We write the echo envelope at total time $t=2\tau$ as $L(t)=e^{-\Gamma(t)}$ with
\begin{align}
\Gamma(t)={}&\sum_i\left[\left(\frac{c_it}{x_i}\right)^{p_i}+\left(\frac{\sqrt{c_i}\,t}{y_i}\right)^2\right]\nonumber\\
&+t\sum_{i\ne\mathrm V^{0*}}\frac{c_if_i}{\theta_i}+\frac{c_{\mathrm V^{0*}}t}{\theta_s}+\frac t{T_{1,\mathrm{eff}}},
\label{eq:gamma}
\end{align}
where $c_i$ is the concentration of species $i$. The terms are as follows.

\textit{Flip-flops within the bath} ($x_i,p_i$). They are computed with second-order cluster-correlation expansion (CCE) \cite{yang} with a dynamical mean field \cite{shineidmf}. The spins outside a cluster act through a mean field \cite{park26} that is not frozen: pairs of bath spins flip-flop jointly in a kinetic Monte Carlo simulation, at golden-rule rates set by their actual detuning. Each configuration contains about 700 spins, and we average 12 configurations with four bath states each. $x_i$ and $p_i$ are fits to the averaged echo.

\textit{Spin-lattice jumps of bath spins} ($y_i$). Each bath spin steps independently between neighboring levels with $T_1=1$~ms. This is close to the measured $T_{1,\mathrm{eff}}$ of \Vz{} and is an assumption for the other species.

\textit{Inversion of bath spins by the pulse} ($f_i/\theta_i$), or instantaneous diffusion \cite{klauder,salikhov}. A static dipolar field is refocused only if its source is not flipped by the refocusing pulse. If every spin of species $i$ is inverted, the echo decays exactly as the free-induction decay due to that species, so $\theta_i=(c\,T_2^*)_i$. The factor $f_i$ accounts for partial inversion. For a rectangular pulse of Rabi frequency $\Omega$ and length $1/2\Omega$, a spin at offset $\delta$ is inverted with probability
\begin{equation}
P(\delta)=\frac{\Omega^2}{\Omega^2+\delta^2}\sin^2\!\left(\frac\pi2\sqrt{1+\delta^2/\Omega^2}\right),
\label{eq:P}
\end{equation}
shown in Fig.~\ref{fig:1}(b). For P1, $f$ is the average of $P$ over the three hyperfine lines. For \Vm{}, $f$ is the mean change $\langle|M-M'|\rangle/2\langle|M|\rangle$ under the corresponding spin-3/2 rotation.

\textit{\Vz{}--\Vz{} pairs} ($\theta_s$). Every \Vz{} is resonant with the observed one, so inversion and flip-flops cannot be separated. We solve the two-spin problem exactly ($5\times5$ levels), including the cubic term, both pulses and the populations of Eq.~(\ref{eq:pop}), and integrate over distance and angle. The two spins have independent Lorentzian offsets with the width given by $T_2^*=8.4~\us$. 

Neither the last term nor the $^{13}$C bath matters much: at 50~ppm the $^{13}$C echo decays in 0.2~s and the $^{13}$C contribution to $T_2^*$ is $363~\us$. Numerical details and convergence tests are given in the Supplemental Material \cite{supp}.

The echo of \Vz{} is also modulated by $a$. The modulation multiplies the envelope, because pure dephasing acts equally on all four $\Delta M=1$ coherences. Reference~\cite{mindarava} removed it in the fit, so $T_2$ here is the $1/e$ time of the envelope.

\section{Results}

\subsection{Strength of each bath}

\begin{figure*}
\includegraphics[width=0.95\textwidth]{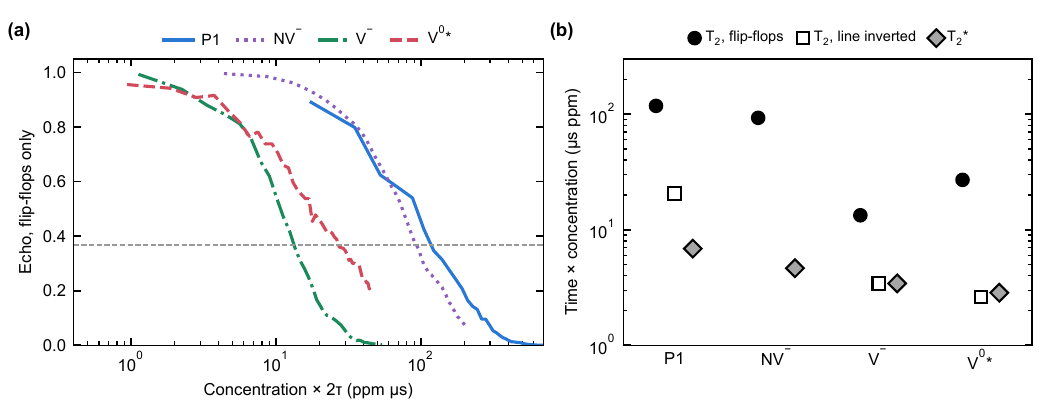}
\caption{\label{fig:2}(a) Echo decay caused by flip-flops within each bath, against concentration times total time. Computed at 1.4~ppm (P1), 0.35~ppm (\NV{}) and 0.03~ppm (\Vm{}, and \Vz{} polarized into $\TT$). Dashed line: $1/e$. (b) $T_2$ and $T_2^*$ times concentration: flip-flops only (circles); one resonance line of the bath completely inverted by the pulse (squares; for P1 the central hyperfine line, for \Vz{} including exchange with the observed spin); and $T_2^*$ (diamonds). The \NV{} lines are too far from resonance to be inverted. The \Vz{} flip-flop value does not scale as $1/c$ and holds at 0.03~ppm.}
\end{figure*}

Figure~\ref{fig:2} and Table~\ref{tab:str} compare the baths at equal concentration.

\begin{table*}
\caption{\label{tab:str}Decoherence of \Vz{} by each bath, as time multiplied by concentration ($\us\,\ppm$). Intervals are 16--84\% from bootstrap resampling of bath configurations. ``Limit'' is the concentration at which that species alone, with $T_1$ processes included, gives $T_2=65~\us$, for $\pi$ pulses of 32~ns and, in parentheses, 16 and 137~ns.}
\begin{ruledtabular}
\begin{tabular}{lcccc}
 & P1 & \NV{} & \Vm{} & \Vz{} ($\TT$)\\
\hline
Spin & 1/2 & 1 & 3/2 & 2\\
$T_2$, flip-flops only & 118 (104--141) & 93 (82--104) & 13.3 (12.1--15.0) & 27 (18--34)\footnote{At 0.03~ppm; 10.6 (8.0--12.9) at 0.3~ppm.}\\
$T_2$, resonance line inverted & 20.6 & --- & 3.4 & 2.6\\
$T_2^*$ & 6.9 & 4.6 & 3.4 & 2.8\footnote{After the $\pi/6$ pulse, which redistributes the populations.}\\
Limit (ppm) & 0.26 (0.22, 0.52) & 1.0 & 0.045 (0.045, 0.059) & 0.033\\
\end{tabular}
\end{ruledtabular}
\end{table*}

\textit{Flip-flops alone.} \Vm{} is the noisiest bath, 8.8 times stronger than P1. It has a large spin, and every pair of \Vm{} is resonant. \Vz{} has a still larger spin but is quieter than \Vm{}. At 0.03~ppm the coupling between neighbors is about 1.6~kHz, ten times smaller than $a$, so the cubic term detunes most flip-flops. This protection depends on concentration. At 0.3~ppm the coupling is comparable to $a$, and $cT_2$ falls from 27 to $10.6~\us\,\ppm$. It also depends on the polarization: with $\TE$ populations at 0.03~ppm the echo is still at 0.60 after 1.5~ms.

\textit{Including the pulse.} The order changes when the refocusing pulse is taken into account. \Vz{} spins share one line, whose cubic structure of a few tens of kHz is far narrower than any practical pulse. The pulse that refocuses the observed spin therefore inverts all of them. The result is $cT_2=2.6~\us\,\ppm$, ten times shorter than from flip-flops alone. It is the same for $\TT$ and $\TE$ populations to within 1\%, so the degree and sign of optical polarization hardly matter. Inversion without exchange would give 2.8--$2.9~\us\,\ppm$, so resonant exchange with the observed spin contributes only about 8\%. Local offsets suppress it; without them $cT_2$ would be 2.0--$2.1~\us\,\ppm$.

The concentration that limits $T_2$ to $65~\us$ is 7.8 times lower for \Vz{} than for P1 with a 32-ns pulse, and 1.4 times lower than for \Vm{} (Table~\ref{tab:str}). Between 16 and 137~ns these factors range from 6.6 to 16 and from 1.3 to 1.8. \NV{} is weaker than P1. Two properties make \Vz{} the strongest source:

(1) \textit{High spin.} The static dipolar field scales with $\langle|M|\rangle$, which is 2.4 times larger for \Vz{} after the first pulse than for P1.

(2) \textit{Tetrahedral symmetry.} It removes the quadratic zero-field splitting, so all \Vz{} respond to the pulse as one line. P1 has three lines, and two of them lie almost entirely outside the pulse bandwidth. \NV{} has a larger spin than P1, but its zero-field splitting moves it out of the pulse bandwidth altogether.

\subsection{Concentrations compatible with the experiment}
\label{sec:conc}

Reference~\cite{mindarava} does not state the lengths of the echo pulses. We therefore simulate a range around a typical value. The reference is $t_\pi=32$~ns, the inversion pulse used by the same group for P1 centers on the same type of X-band spectrometer \cite{blinder}. The range extends from 16~ns, a short pulse for such an instrument, to 137~ns. The upper end corresponds to the weaker microwave field of the spin-lock experiment in the same work, which matches the $^{13}$C Larmor frequency ($\Omega=3.66$~MHz) and used a different resonator and amplifier. The inversion probability of the central P1 line is 0.99, 0.95 and 0.37 at 16, 32 and 137~ns; for \Vm{} it is 0.99, 0.97 and 0.51.

\begin{figure}
\includegraphics[width=0.90\columnwidth]{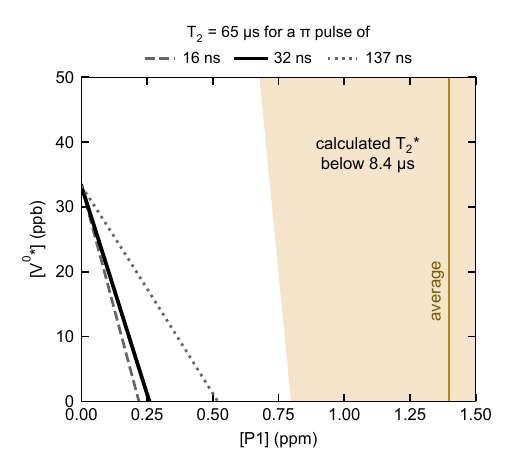}
\caption{\label{fig:3}Concentrations of P1 and \Vz{} that give $T_2=65~\us$, for three $\pi$-pulse lengths and without \Vm{} or \NV{}. In the shaded region these spins alone give $T_2^*$ below the measured $8.4~\us$. Vertical line: average [P1] of the crystal.}
\end{figure}

Figure~\ref{fig:3} shows the combinations of [P1] and [\Vz{}] that give $T_2=65~\us$. Any additional spin moves a crystal below these lines, so the axis intercepts are upper bounds.

\textit{P1.} The dephasing time bounds [P1] independently of the pulse. The bath alone gives $T_2^*=6.9~\us\,\ppm/c$, so $T_2^*=8.4~\us$ requires $[\mathrm{P1}]\le0.80$~ppm. The average value of 1.4~ppm would give $4.8~\us$. We conclude that the probed volume contains less paramagnetic nitrogen than the average, which is plausible because the P1 distribution was reported to be inhomogeneous. Conversion of P1 to \NV{} does not help, because \NV{} dephases more strongly per spin than P1.

The echo gives a tighter bound for short pulses: 0.26~ppm at 32~ns and 0.22~ppm at 16~ns, against 0.52~ppm at 137~ns. With the average of 1.4~ppm, $T_2$ would be only 11--$26~\us$ over this range.

\textit{Which spin limits $T_2$?} The coherence times alone do not decide this. If P1 limits $T_2$, the pulse length determines how much of $T_2^*$ it explains. At 32~ns, 0.26~ppm of P1 gives $T_2^*=25~\us$, and other sources of broadening, such as strain or field inhomogeneity, must account for the rest of the measured width. At 137~ns it is $13~\us$. P1 alone would give both values only at about 175~ns, outside the simulated range.

\textit{Vacancies.} The bounds are 33~ppb for \Vz{} (36~ppb for $\TE$ populations) at any pulse length, and 45, 45 and 59~ppb for \Vm{} at 16, 32 and 137~ns. If a vacancy limits $T_2$, the bath spins again account for only part of $T_2^*$. For example, 20~ppb of \Vz{} with 0.1~ppm of P1 gives $T_2^*=41~\us$.

\textit{\NV{}.} $T_2^*$ is again the tighter constraint and limits [\NV{}] to 0.54~ppm.

The same analysis applies to the natural-abundance crystal of Ref.~\cite{mindarava}. There $^{13}$C alone gives $T_2^*=3.3~\us$ if nuclei within 5~\AA{} are excluded, close to the measured $3.7~\us$; the value depends on this radius \cite{supp}. The $^{13}$C echo decays only in about 1~ms. The strain-corrected $T_2$ of $26.3~\us$ must then come from electron spins, and it bounds [\Vz{}] at 0.10~ppm.

\subsection{Proposed experiments}

\begin{figure*}
\includegraphics[width=\textwidth]{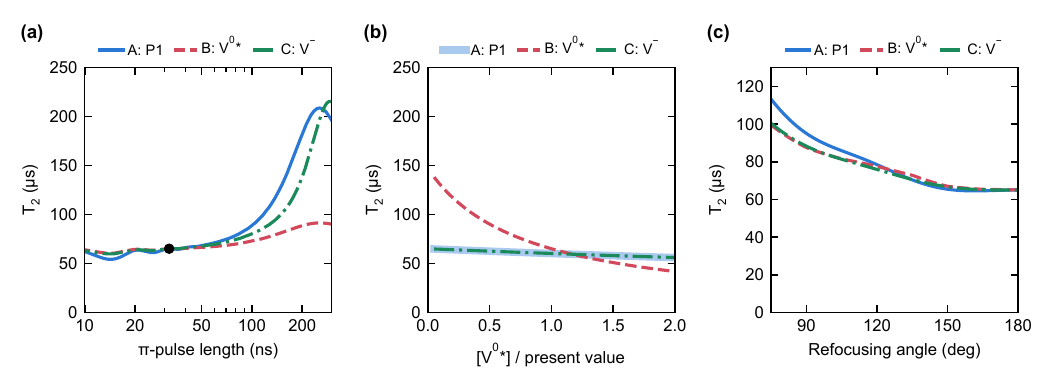}
\caption{\label{fig:4}Predicted $T_2$ for three scenarios that all give $65~\us$ at $t_\pi=32$~ns (dot): (A) 0.26~ppm P1; (B) 20~ppb \Vz{} and 0.1~ppm P1; (C) 29~ppb \Vm{} and 0.1~ppm P1. (a) Against the length of a rectangular $\pi$ pulse. (b) Against the \Vz{} concentration, set by optical excitation, at 32~ns. In A and C, 3~ppb of \Vz{} is added as the present value. (c) Against the refocusing angle at the Rabi frequency of the 32-ns pulse.}
\end{figure*}

Three simple scenarios reproduce $T_2=65~\us$ at 32~ns: (A) 0.26~ppm of P1; (B) 20~ppb of \Vz{} with 0.1~ppm of P1; (C) 29~ppb of \Vm{} with 0.1~ppm of P1. Figure~\ref{fig:4} and Table~\ref{tab:scen} show how they respond to three experimental controls.

\begin{table}
\caption{\label{tab:scen}Predicted $T_2$ ($\us$) for the scenarios of Fig.~\ref{fig:4}.}
\begin{ruledtabular}
\begin{tabular}{lccc}
 & A: P1 & B: \Vz{} & C: \Vm{}\\
\hline
$t_\pi=16$ ns & 56 & 61 & 60\\
$t_\pi=32$ ns & 65 & 65 & 65\\
$t_\pi=50$ ns & 68 & 66 & 68\\
$t_\pi=100$ ns & 89 & 73 & 80\\
$t_\pi=137$ ns & 116 & 79 & 94\\
$t_\pi=200$ ns & 182 & 89 & 138\\
{[\Vz{}]} halved & 62 & 90 & 62\\
{[\Vz{}]} doubled & 56 & 42 & 56\\
Refocusing angle $90^\circ$ & 95 & 87 & 88\\
\end{tabular}
\end{ruledtabular}
\end{table}

\textit{Pulse length.} Lengthening the $\pi$ pulse moves the P1 and \Vm{} lines out of its bandwidth. From 32 to 200~ns, $T_2$ increases by a factor of 2.8 for P1 and 2.1 for \Vm{}, but only by 1.4 for \Vz{}, which is always inverted. The increase in B comes from the 0.1~ppm of P1 in that scenario. Pulses of about 140~ns or longer are needed for a clear distinction. The oscillations in Fig.~\ref{fig:4}(a) are side lobes of the rectangular pulse; shaped pulses or an inhomogeneous microwave field would smooth them.

\textit{Optical excitation.} Lower laser power or a shorter laser pulse reduces only the \Vz{} concentration, provided that the charge states do not change. Halving [\Vz{}] raises $T_2$ from 65 to $90~\us$ if \Vz{} dominates and changes it by a few percent otherwise.

\textit{Refocusing angle.} Reducing the angle is the standard test for instantaneous diffusion. It does not separate the species here: at $90^\circ$, $T_2$ increases to 87--$95~\us$ in all three scenarios, because a short pulse acts on P1, \Vm{} and \Vz{} alike. It would show only that inversion by the pulse, and not the internal dynamics of the bath, limits $T_2$.

The first two measurements together identify the dominant species: P1 and \Vm{} respond to the pulse length, and \Vz{} to the light. P1 and \Vm{} differ in how fast $T_2$ grows with the pulse length. Two further data would make the comparison quantitative. One is the length and shape of the echo pulses. The other is the concentration of P1, \Vm{} and \NV{} in the irradiated volume that gives the \Vz{} echo.

\section{Discussion}

The earlier picture of a spin bath as a source of fluctuating fields does not describe \Vz{} well. Its own flip-flops are slowed by a cubic splitting of only 16~kHz as long as the concentration is below about 0.1~ppm. What makes \Vz{} harmful to its own coherence is that identical spins cannot be told apart by the pulse. High symmetry, which makes the defect attractive for hyperpolarization in randomly oriented particles \cite{mindarava}, is therefore also the reason for its strong self-decoherence. This sets a trade-off for hyperpolarization: more \Vz{} spins increase the polarization source but shorten $T_2$ as $2.6~\us\,\ppm/c$.

For material design, the bounds set a scale. A $T_2$ above $65~\us$ measured with short pulses requires P1 below about 0.2~ppm and \Vm{} and \Vz{} each below a few tens of ppb. Which to reduce first in the crystal of Ref.~\cite{mindarava} depends on the dominant species. Pulses longer than about 100~ns recover part of the coherence that P1 and \Vm{} remove, but not the part that \Vz{} removes. Growth with $^{15}$N removes the central P1 line. Each remaining line holds one half instead of one third of the P1 spins, so the P1 spins flip-flop faster. Without inversion by the pulse, this shortens $T_2$ by a factor of 1.17 relative to $^{14}$N. A semiclassical model of the flip-flop rate gives a similar factor of 1.23 for \NV{} at 300~G \cite{shineiiso}. With the pulse included, the suppressed inversion outweighs this loss and raises the P1 bound at 32~ns from 0.26 to 1.05~ppm, but $^{15}$N does not act on \Vm{} or \Vz{} \cite{supp}.

Several assumptions limit the accuracy.
The pulse is rectangular, of unreported length. Between 16 and 137~ns the P1 bound changes by a factor of 2.4 and the \Vm{} bound by 1.3; the \Vz{} bound is constant.
$T_1=1$~ms was assumed for P1, \Vm{} and \NV{}. With 2~ms for P1, its limit rises by 2\% at 32~ns and 4\% at 137~ns.
The statistical uncertainty of the P1 flip-flop term moves the P1 limit by at most 2\% at 32~ns and 5\% at 137~ns.
Decay channels are treated as independent, and multivacancy complexes are omitted.

\section{Conclusion}

Per spin, the excited neutral vacancy is the strongest source of its own echo decay among the spins expected in irradiated diamond, about 7 to 16 times stronger than P1 for $\pi$ pulses of 16 to 137~ns. High spin gives it a large moment, and tetrahedral symmetry places all \Vz{} on one line that the pulse inverts as a whole. For the $^{12}$C-enriched crystal measured by Mindarava \textit{et al.}, the measured $T_2$ bounds the concentrations in the probed volume at 33~ppb for \Vz{}, 45--59~ppb for \Vm{} and 0.22--0.52~ppm for P1. Measuring $T_2$ against pulse length and against optical excitation would show which of these spins sets the limit.

\begin{acknowledgments}
This work was supported by JSPS KAKENHI Grant Number 25K17636.
\end{acknowledgments}

\section*{Data availability}
The coherence curves, summary tables and scripts that support the findings of this article are available from the author upon reasonable request.

\bibliography{refs}

\clearpage
\onecolumngrid
\setcounter{section}{0}\setcounter{table}{0}\setcounter{figure}{0}\setcounter{equation}{0}
\renewcommand{\thesection}{S\Roman{section}}
\renewcommand{\thetable}{S\Roman{table}}
\renewcommand{\thefigure}{S\arabic{figure}}
\renewcommand{\theequation}{S\arabic{equation}}
\renewcommand{\theHsection}{S.\arabic{section}}
\renewcommand{\theHtable}{S.\arabic{table}}
\renewcommand{\theHfigure}{S.\arabic{figure}}
\renewcommand{\theHequation}{S.\arabic{equation}}
\begin{center}
\textbf{\large Supplemental Material for ``Strong spin decoherence caused by high spin and tetrahedral symmetry of the excited neutral vacancy in diamond''}
\end{center}
\vspace{1ex}

\section{Flip-flops within the bath}

\textit{Geometry.} Bath spins are placed uniformly at random in a sphere of radius $5.5\,\bar r$ around the observed \Vz{}, where $\bar r=n^{-1/3}$ is the mean spacing, excluding 5~\AA{} around it. This gives about 700 spins. The field is $B=342.03$~mT along $z\parallel[100]$.

\textit{Expansion.} The echo is computed with second-order cluster-correlation expansion (CCE) \cite{yang} from pure product states of the bath. For each of 12 configurations, four states are drawn from the populations of the species. Pairs up to a distance $r_\mathrm{dip}$ are treated as quantum clusters: $4\,\bar r$ for P1 and $3\,\bar r$ for the other baths. All spins outside a cluster act on it through their mean field.

\begin{figure}[h]
\includegraphics[width=0.95\textwidth]{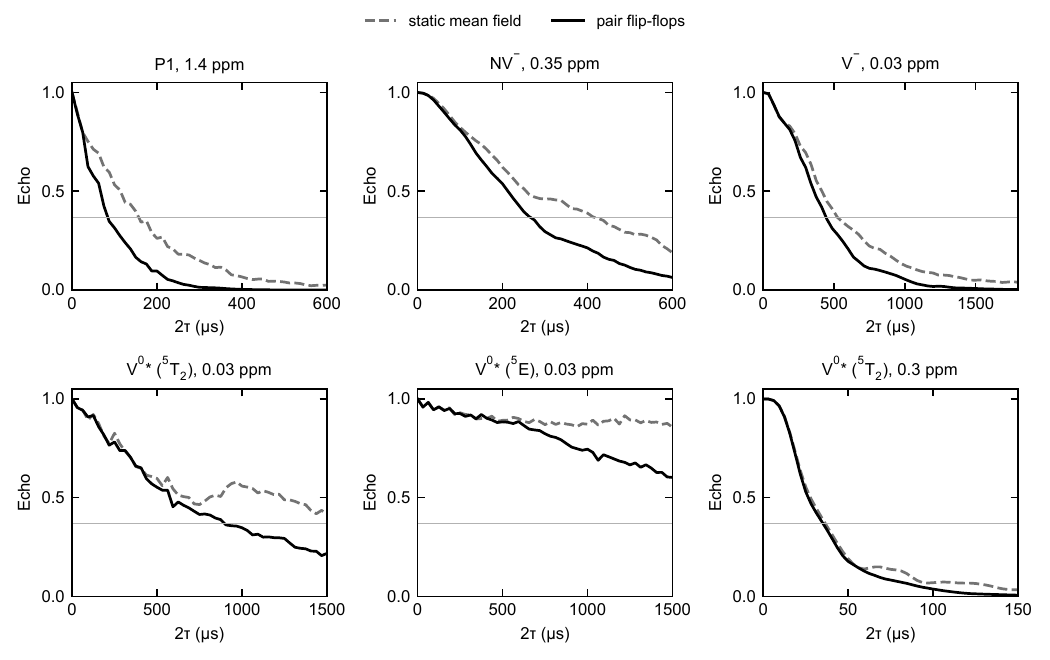}
\caption{\label{fig:S1}Echo decays caused by the bath alone, without inversion of bath spins by the pulse. Dashed: static mean field. Solid: pair flip-flops. Horizontal line: $1/e$. Averages of 12 configurations (6 for \Vz{} at 0.3~ppm) with four bath states each.}
\end{figure}

\textit{Mean field.} In the static limit the outer spins stay in their initial states \cite{park26}. In the pair flip-flop treatment \cite{shineidmf}, a kinetic Monte Carlo simulation moves the bath: any two spins closer than $4\,\bar r$ can make a joint transition that conserves the total $M$. The rate follows from the golden rule with the actual detuning of the pair in the current mean field. Transitions that change the Zeeman energy by more than 10~MHz are excluded. The time axis is divided into $2K$ steps with $K=48$. Figure~\ref{fig:S1} compares the two treatments. Flip-flops shorten $T_2$ by a factor of 1.9 for P1, 1.6 for \NV{} and 1.2 for \Vm{}.

\textit{Pair propagation.} For \Vm{} and \Vz{} the pairs are propagated with the secular part of the dipolar coupling. On 200 pairs of each species, including the 60 closest, this agrees with the full Hamiltonian to better than $3\times10^{-7}$. For P1 and \NV{} the full Hamiltonian is used.

\textit{Fits.} The averaged echoes are fitted for $L>0.2$ with $\exp[-(ct/x)^p]$ (Table~\ref{tab:S1}). These fits enter Eq.~(3) of the main text. For \Vz{} the scaling with $ct$ is only approximate, because $a$ sets a fixed energy scale. The fit at 0.03~ppm is used, which is the concentration range of interest; there this term contributes less than 0.1 to $\Gamma$ at $65~\us$.

\begin{table}[h]
\caption{\label{tab:S1}Parameters of Eq.~(3) of the main text. $x$ ($\us\,\ppm$) and $p$: fits to the pair flip-flop echo. $y$ ($\us\,\ppm^{1/2}$): spin-lattice jumps with $T_1=1$~ms (1.03~ms for \Vz{}). $\theta$ ($\us\,\ppm$): complete inversion of all lines of the species; for \Vz{} the two-spin value $\theta_s$. $f$: effective inverted fraction for $\pi$ pulses of 16, 32 and 137~ns.}
\begin{ruledtabular}
\begin{tabular}{lccccccc}
 & $x$ & $p$ & $y$ & $\theta$ & $f$(16 ns) & $f$(32 ns) & $f$(137 ns)\\
\hline
P1 & 123.4 & 1.07 & 172 & 6.86 & 0.389 & 0.319 & 0.125\\
\NV{} & 95.7 & 1.47 & 109 & 4.65 & 0 & 0 & 0\\
\Vm{} & 13.6 & 1.68 & 86 & 3.43 & 0.992 & 0.968 & 0.694\\
\Vz{} ($\TT$) & 27.7 & 0.96 & 70 & 2.63 & 1 & 1 & 1\\
\Vz{} ($\TE$) & 80.8 & 1.21 & 70 & 2.63 & 1 & 1 & 1
\end{tabular}
\end{ruledtabular}
\end{table}

\section{Convergence}

Table~\ref{tab:S2} lists tests on the first four configurations of each bath, with only the stated parameter changed.
Varying the pair cutoff from its main value within 2--$4\,\bar r$ changes $T_2$ by at most 4\% for P1, \Vm{} and \Vz{}, and doubling the number of time steps changes it by 1\% for P1. These changes are smaller than the statistical uncertainty, which is 10--20\% for P1 and \Vm{} and larger for \Vz{}. In the static mean field, by contrast, the P1 value more than doubles at $2\,\bar r$. We attribute the difference to the moving mean field, which accounts for the pairs beyond the cutoff.

\begin{table}[h]
\caption{\label{tab:S2}Convergence of the bath-only $T_2$ ($\us$), pair flip-flops, average of the same four configurations. ``Main'' is the setting used for the main results.}
\begin{ruledtabular}
\begin{tabular}{lcccc}
Bath & Changed setting & $T_2$ & $T_2$ (main setting) & Ratio\\
\hline
\Vm{}, 0.03 ppm & $r_\mathrm{dip}=2\,\bar r$ & 550 & 538 & 1.02\\
P1, 1.4 ppm & $r_\mathrm{dip}=3\,\bar r$ & 85 & 85 & 1.01\\
P1, 1.4 ppm & $r_\mathrm{dip}=2\,\bar r$ & 88 & 85 & 1.04\\
\Vz{} ($\TT$), 0.03 ppm & $r_\mathrm{dip}=2\,\bar r$ & 1383 & 1337 & 1.03\\
P1, 1.4 ppm & $K=96$ & 84 & 85 & 0.99\\
\Vm{}, 0.03 ppm & $r_\mathrm{dip}=4\,\bar r$ & 534 & 538 & 0.99
\end{tabular}
\end{ruledtabular}
\end{table}

\section{Dephasing}

For a frozen bath of randomly placed spins the free-induction decay is exponential, and
\begin{equation}
\frac1{T_2^*}=\frac{8\pi^2}{9\sqrt3}\,2\pi J\,n\langle|M|\rangle,\qquad J=\frac{\mu_0g_1g_2\mu_B^2}{4\pi h}=52.1~\mathrm{MHz\,nm^3}.
\end{equation}
This gives $cT_2^*=6.86~\us\,\ppm$ for P1. A numerical average over 1500 configurations gives 6.94 (6.69--7.24). For \Vm{}, $cT_2^*=3.43~\us\,\ppm$. For \Vz{} it is 2.57 ($\TT$) and 3.43 ($\TE$) before the first pulse, and 2.85 and 2.87 after the $\pi/6$ pulse, which are the relevant values. For \NV{} the zero-field splitting tilts the quantization axis, so the value was computed numerically with 300 configurations: 4.65 (4.44--4.85)~$\us\,\ppm$.

\section{Two-spin calculation for \Vz{}}

The observed \Vz{} (spin 1) and a second one (spin 2) evolve under
\begin{equation}
\mathcal H/h=a\,(O_1+O_2)+V\left[S_{z1}S_{z2}-\tfrac12(S_{x1}S_{x2}+S_{y1}S_{y2})\right]+\tfrac\Delta2(S_{z1}-S_{z2}),
\end{equation}
where $O_{1,2}$ are the diagonal cubic operators of the main text, $V$ is the dipolar coupling and $\Delta$ the difference of the local offsets. Both spins start with the populations of Eq.~(2) of the main text. The pulses $\beta=\pi/6$ and the refocusing rotation act on both. Large common offsets select the echo: only the part of the density matrix whose total coherence order is reversed by the refocusing pulse is kept.

The echo with one partner at coupling $V$, $s(t,V)$, gives in a dilute random ensemble
\begin{equation}
\Gamma_s(t)\,s(t,0)=n\int d^3r\,[s(t,0)-s(t,V(\mathbf r))].
\end{equation}
The integral is averaged over $\Delta$ with a Lorentzian of 37.9~kHz half width, twice the width that corresponds to $T_2^*=8.4~\us$. We fit $\Gamma_s=ct/\theta_s$ for $t=10$--$100~\us$. The largest residual is about 6\% for a refocusing angle of $180^\circ$.

\begin{figure}[h]
\includegraphics[width=0.95\textwidth]{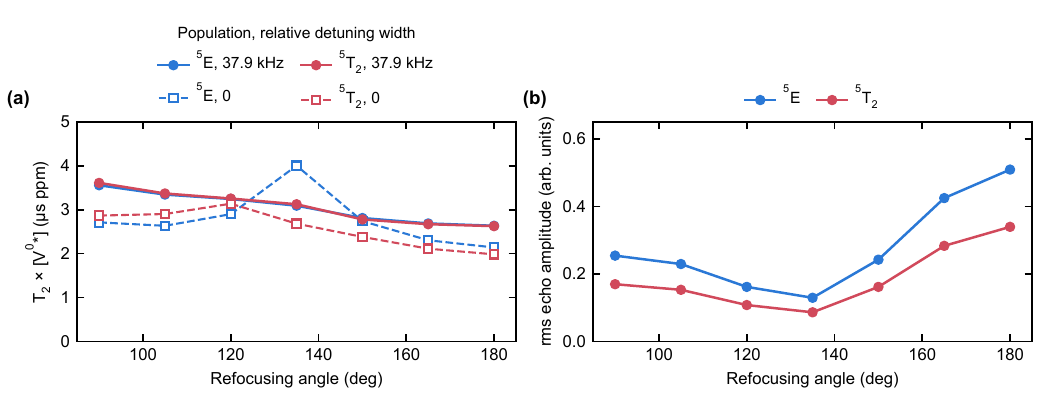}
\caption{\label{fig:S2}Two-spin calculation. (a) $T_2$ times concentration for \Vz{} alone, against refocusing angle, with (filled) and without (open) a distribution of the relative offset. (b) Root-mean-square echo amplitude over $10$--$100~\us$, for spins with equal microwave coupling.}
\end{figure}

Figure~\ref{fig:S2} shows $\theta_s$ against the refocusing angle. At $180^\circ$ it is 2.63 for both populations. Without offsets, exchange is fully resonant and $\theta_s$ decreases to 2.14 ($\TE$) and 1.98 ($\TT$). The echo amplitude has a minimum near $135^\circ$, where the fits are least reliable (residual up to 13\% with offsets and 34\% without).

\section{Enrichment with $^{15}$N}

With $^{14}$N, the central ($m_I=0$) P1 line lies close to \Vz{}, and a short pulse inverts it. $^{15}$N has $I=1/2$ and hence no central line. We repeated the P1 calculation for $^{15}$N, with the hyperfine constants scaled by the ratio 1.403 of the nuclear moments per spin.

\textit{Line positions.} We diagonalized the electron--nuclear Hamiltonian of P1 for this field, including the nuclear Zeeman energy and, for $^{14}$N, the quadrupole coupling ($-3.97$~MHz). The $^{15}$N lines lie at $-69.4$ and $+61.7$~MHz from \Vz{}. The $^{14}$N lines lie at $-97.4$, $-3.4$ and $+89.8$~MHz. Second-order hyperfine shifts move the central one 0.85~MHz closer to \Vz{} than the difference in $g$ alone. These positions and the corresponding line intensities are used for the inversion by the pulse here and in the main text. In the flip-flop calculation the splitting enters as a first-order shift, because a shift common to all spins of a line does not affect their exchange.

\textit{Flip-flops.} The pair flip-flop calculation was run at 1.4~ppm with the same 12 spin configurations as for $^{14}$N. Each line now contains one half of the P1 spins instead of one third, so more pairs are resonant. $cT_2$ from flip-flops alone falls from 118 to $101~\us\,\ppm$ (91--112). The ratio of the two is 0.85 (0.74--0.93).

\textit{Result.} The inverted fraction of P1 falls from 0.32 to 0.015 for a 32-ns pulse. This gain far exceeds the loss from faster flip-flops: the P1 concentration that limits $T_2$ to $65~\us$ rises from 0.26 to 1.05~ppm. For pulses of 30--300~ns the limit stays between 0.88 and 1.2~ppm, so it depends only weakly on the pulse length. Shorter pulses still invert part of the $^{15}$N lines, up to 0.11 for rectangular pulses of 10--20~ns, and the limit falls to 0.54~ppm at 20~ns.

$^{15}$N enrichment does not lengthen $T_2^*$, which depends only on the total P1 concentration, and it does not act on \Vm{} or \Vz{}. It therefore also serves as a test. For the scenarios of the main text at 32~ns, replacing $^{14}$N by $^{15}$N at the same concentrations raises $T_2$ from $65~\us$ to $183~\us$ if P1 dominates, but only to 88--$89~\us$ if \Vm{} or \Vz{} dominates. The remaining limit is then set by the vacancies.

\begin{figure}[h]
\includegraphics[width=0.95\textwidth]{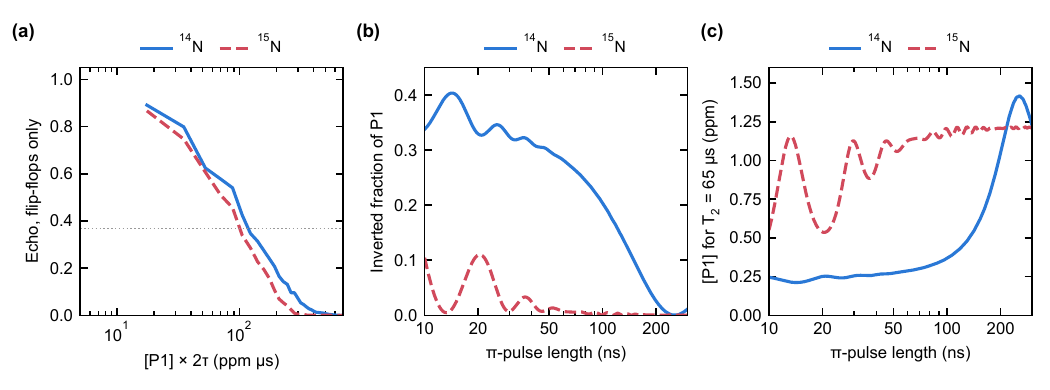}
\caption{\label{fig:S3}P1 baths with $^{14}$N and $^{15}$N. (a) Echo decay from pair flip-flops alone, computed at 1.4~ppm. Dotted line: $1/e$. (b) Fraction of P1 inverted by a rectangular $\pi$ pulse resonant with \Vz{}. (c) P1 concentration that alone gives $T_2=65~\us$, with flip-flops, inversion by the pulse and $T_1$ processes included.}
\end{figure}

\begin{table}[h]
\caption{\label{tab:S3}Effect of $^{15}$N enrichment. $f$: inverted fraction of P1. Limit: P1 concentration (ppm) that alone gives $T_2=65~\us$. Last columns: $T_2$ ($\us$) for 1.4~ppm of P1 alone.}
\begin{ruledtabular}
\begin{tabular}{ccccccc}
 & \multicolumn{2}{c}{$f$} & \multicolumn{2}{c}{Limit} & \multicolumn{2}{c}{$T_2$ at 1.4 ppm}\\
$t_\pi$ (ns) & $^{14}$N & $^{15}$N & $^{14}$N & $^{15}$N & $^{14}$N & $^{15}$N\\
\hline
16 & 0.389 & 0.045 & 0.22 & 0.81 & 11 & 40\\
20 & 0.329 & 0.110 & 0.25 & 0.54 & 13 & 27\\
32 & 0.319 & 0.015 & 0.26 & 1.05 & 13 & 51\\
50 & 0.299 & 0.012 & 0.27 & 1.07 & 14 & 52\\
100 & 0.203 & 0.001 & 0.37 & 1.20 & 19 & 57\\
137 & 0.125 & 0.003 & 0.52 & 1.18 & 26 & 56\\
200 & 0.025 & 0.001 & 1.05 & 1.21 & 51 & 58
\end{tabular}
\end{ruledtabular}
\end{table}

\section{Nuclear spins}

For 50~ppm $^{13}$C, point-dipolar coupling with an exclusion radius of 5~\AA{} gives $T_2^*=363~\us$ and an echo decay time of 0.21~s. For natural abundance (1.07\%) it gives $T_2^*=3.3~\us$ and 0.99~ms. The $T_2^*$ values are exact averages over the occupation of all lattice sites, with the coupling $A_{zz}$ only (high field).

\textit{Exclusion radius.} At 50~ppm the radius does not matter: without exclusion $T_2^*$ is $362~\us$. At natural abundance it does (Table~\ref{tab:S4}). Strongly coupled nuclei give satellite lines and an initial loss of signal rather than a broadening of the main line, so excluding them is justified, but the radius of 5~\AA{} was not determined independently. The agreement with the measured $3.7~\us$ and stretching exponent 1.7 \cite{mindarava} is therefore not a strict test of the calculation. The results for the $^{12}$C-enriched crystal are unaffected.

\textit{Comparison with \NV{}.} In this model \NV{} gives nearly the same $T_2^*$ as \Vz{}, because both are observed on a $\Delta M=1$ transition with almost the same $g$. The measured $^{13}$C limit of \NV{} is shorter, $1.48~\us$ above 1731~G \cite{blinder}. Part of the difference lies in the decay shape: expressed as full width at half maximum, the measured values are 215~kHz for \NV{} and about 133~kHz for \Vz{}. The rest must come from nearby $^{13}$C, which the point-dipole model does not describe. The spin density of \NV{} extends to about 7~\AA{} from the vacancy and gives resolved satellites for about 60 carbon sites \cite{blinder}. The contact interaction in this tail adds to the dipolar coupling of $^{13}$C at intermediate distances. Couplings too weak to give resolved satellites then broaden the main line. A \Vz{} spin density with a smaller tail would explain its longer $T_2^*$, but this is a hypothesis. At low field $T_2^*$ is shorter, because the nuclear quantization axis follows the hyperfine field: with the same exclusion radius we obtain 3.3~$\us$ for \NV{} at 3420~G and 2.1~$\us$ at 25~G.

\textit{Proposed tests.} Two studies could test this hypothesis. (1) First-principles calculations of the $^{13}$C hyperfine tensors at each carbon site, for \Vz{} (${}^5A_2$) and \NV{}. Used in place of the point-dipolar couplings in the average above, they would remove the need for an exclusion radius. Reproducing the measured $1.48~\us$ of \NV{} would validate the method before it is applied to \Vz{}. (2) A Fourier transform of the \Vz{} free-induction decay or echo of a natural-abundance crystal over a wide frequency range, as done for \NV{} in Ref.~\cite{blinder}. The positions and intensities of the $^{13}$C satellites would give the hyperfine couplings and the number of carbon sites with resolved splittings.

\begin{table}[h]
\caption{\label{tab:S4}Dephasing by $^{13}$C at natural abundance and 342~mT, point-dipolar coupling. $T_2^*$ is the $1/e$ time ($\us$), $n$ the exponent of a stretched-exponential fit and FWHM the line width of that fit (kHz).}
\begin{ruledtabular}
\begin{tabular}{lccccccc}
 & & \multicolumn{3}{c}{\Vz{}, $\mathbf B\parallel[100]$} & \multicolumn{3}{c}{\NV{}, $\mathbf B\parallel[111]$}\\
Exclusion radius & Excluded sites & $T_2^*$ & $n$ & FWHM & $T_2^*$ & $n$ & FWHM\\
\hline
None & 0 & 1.7 & 1.0 & 189 & 1.9 & 1.0 & 173\\
4~\AA & 46 & 2.6 & 1.6 & 180 & 2.6 & 1.5 & 171\\
5~\AA & 86 & 3.3 & 1.8 & 149 & 3.3 & 1.8 & 152\\
Measured & & 3.7 \cite{mindarava} & 1.7 & 133 & 1.48 \cite{blinder} & 1 & 215\\
\end{tabular}
\end{ruledtabular}
\end{table}

\end{document}